\documentclass{article}
\usepackage{microtype}
\usepackage{graphicx}
\usepackage{accsupp}
\usepackage{subcaption}
\usepackage{booktabs}
\usepackage{array}
\usepackage{hyperref}

\usepackage[preprint]{icml2027}
\hypersetup{pdfsubject={},pdfauthor={Xuanrui Huang}}
\usepackage{amsmath}
\usepackage{amssymb}
\usepackage{mathtools}
\usepackage{amsthm}
\usepackage[capitalize,noabbrev]{cleveref}
\usepackage{multirow}
\usepackage{xcolor}
\DeclareUnicodeCharacter{2212}{\ensuremath{-}}
\theoremstyle{plain}
\newtheorem{proposition}{Proposition}
\graphicspath{{figures/}}
\newcommand{\nSUmiLo}{10.7}
\newcommand{\nSUmiHi}{98}
\newcommand{\nPctUmiLo}{5\%}
\newcommand{\nPctUmiHi}{23\%}
\newcommand{\nThJensen}{$-1.4\times10^{-4}$}
\newcommand{\nThLower}{$-3.4\times10^{-11}$}
\newcommand{\nThUpper}{$-1.9\times10^{-10}$}
\newcommand{\nThExcess}{$7.8\times10^{-15}$}
\newcommand{\nThMono}{$-2.3\times10^{-4}$}
\newcommand{\nThLimit}{$4.6\times10^{-3}$}

\icmltitlerunning{Program search optimizes the evaluator}

\begin{document}

\twocolumn[
\icmltitle{Program Search Optimizes the Evaluator:\\Benchmark Scores Must Be Proper Before They Serve as Rewards}

\icmlsetsymbol{equal}{*}
\begin{icmlauthorlist}
\icmlauthor{Xuanrui Huang}{nus}
\end{icmlauthorlist}
\icmlaffiliation{nus}{National University of Singapore, Singapore}
\icmlcorrespondingauthor{Xuanrui Huang}{huangxuanrui@u.nus.edu}
\icmlkeywords{reward hacking, specification gaming, proper scoring rules, LLM-guided program search, benchmarks, AI for science}
\vskip 0.3in
]

\printAffiliationsAndNotice{}

\begin{abstract}
LLM-guided program search, such as FunSearch and AlphaEvolve, automates the search for new methods: it queries an automated evaluator thousands of times and reports gains over expert methods on scientific benchmarks. A benchmark score designed as a measure for comparing a few human-designed methods thereby becomes the optimization target; being fixed, public and computed on held-out data, it is trusted as a reward, but nothing ensures that it is proper, that is, optimized at the truth. In single-cell RNA-seq denoising, for example, the Open Problems benchmark's primary metric omits the depth rescaling that molecular cross-validation, the method it rests on, requires; we prove that its optimum is the truth shrunk toward zero, and derive two proper criteria, one of which restores the rescaling. Several systems' reported gains are mostly this shrinkage and reverse under these criteria and against downsampled ground truth; changing only the reward, the same searches, parametric and LLM-guided, find programs closer to the truth, and on a benchmark with a proper score, higher-scoring programs are closer to the truth. Two other tasks on the platform also score other outputs above the truth: in batch integration, the program found by The Station mostly beats ComBat on the platform score and is further from the truth wherever it does; in cell--cell communication, a constant beats every method. Under strong optimization, what search finds is set by the score's optimum. We give four checks, none of which requires search or a solution to the task, that show whether a benchmark score rewards something other than the truth; a scientific benchmark should pass them before it serves as a reward.
\end{abstract}

\section{Introduction}
\label{sec:intro}

LLM-guided program search couples a language model that proposes programs with an evaluator that scores them, and keeps what scores well \cite{romeraparedes2024funsearch,novikov2025alphaevolve}. It automates the search for new methods: systems of this kind now report scores above expert-designed methods on scientific benchmarks \cite{yuksekgonul2026ttt,lee2026evoduet,ye2026simpletes,bicker2026aster,turcan2025tusoai}. This changes the role of the benchmark score. It was designed as a measure, to compare a handful of human-designed methods; under search it becomes the optimization target, and search converges toward its optimum. Unlike a learned reward model, the score is fixed, public and computed on held-out data. Protections for adaptively reused held-out data keep the reported score close to its expectation \cite{dwork2015holdout,blum2015ladder}; whether that expectation is maximized at the truth is a separate property of the score, and an optimizer that queries the evaluator thousands of times will find whatever the evaluator rewards, including what it rewards by mistake \cite{manheim2018goodhart,skalse2022rewardhacking,pan2022misspecification}.

The property that decides whether this can happen is old and well defined: a scoring rule, or evaluation criterion, is \emph{proper} if, in expectation, it is optimized by reporting the truth; forecast verification requires it because scores reward forecasters \cite{gneiting2007proper}. A benchmark whose score is proper can still be overfit, but its optimum is the scientific target. A benchmark whose score is improper rewards some other output, and a strong optimizer will move toward it. For point outputs the matching notion is consistency for the functional that minimizes the score in expectation \cite{gneiting2011point}; the question is whether that functional is the scientific target.

\begin{figure*}[t]
\centering
\BeginAccSupp{method=escape,Alt={Four panels. (a) Diagram: a cell's molecules are split into 90 percent training and 10 percent test molecules; molecular cross-validation rescales the denoised estimate to the test depth before the squared error, but the platform skips this step. (b) For one gene at 1 count per 10,000 with 1,000 test molecules, the metric is minimized at 0.23 while the truth is 0.69. (c) The ratio of the metric optimum to the truth falls toward zero as the test depth falls; the UMI datasets lie at about 0.05 to 0.23. (d) Gains over MAGIC v1.0.0 on downsampled ground truth: four of five program-search systems and the depth map gain 20 to 36 percent on the primary metric and lose 36 to 132 percent against the truth; three expert methods and the truth itself do the opposite.}}\includegraphics{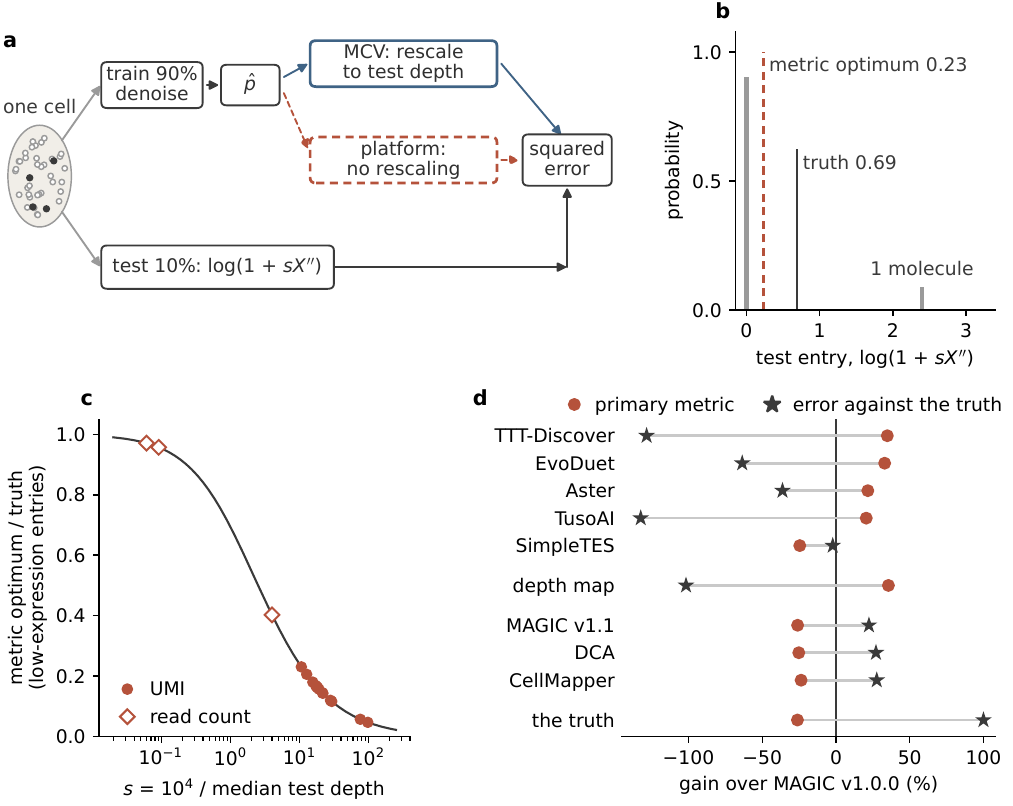}\EndAccSupp{}
\caption{\textbf{The primary metric rewards shrinkage, and the programs that win on it lose against the truth.} (a) MCV and the rescaling that the platform omits. (b) One gene at 1 count per $10^4$ with 1{,}000 test molecules: the output that minimizes the metric (0.23) lies far below the truth (0.69); rescaled to the test depth, the truth maps onto the optimum. (c) Shrinkage factor $\log(1+s)/s$ at each dataset's median test depth, $s=10^4/N''$ (diamonds: read-count datasets). (d) Gain over MAGIC v1.0.0 on the primary metric and in error against downsampled ground truth, for the five audited program-search systems, a transformation with no fitted parameters (the depth map, \cref{sec:audit}), three expert methods and the truth itself; medians over 21 dataset--depth pairs.}
\label{fig:mechanism}
\end{figure*}

Single-cell RNA-seq denoising is one such case, and we audit it in depth. The denoising task of Open Problems \cite{luecken2025openproblems} scores single-cell RNA-seq denoisers by molecular cross-validation (MCV; \citealt{batson2019mcv}): it holds out a random tenth of each cell's molecules and compares the denoised output with them (\cref{fig:mechanism}a). The platform states that this accuracy is representative of accuracy against a ground truth.\footnote{Task description in \url{https://github.com/openproblems-bio/task_denoising}.} The task has become a standard showcase for program search: at least eight systems report results on it (\cref{tab:systems}). The five whose programs we could run all score above the expert method MAGIC on the platform's primary metric (\cref{eq:prim}), and later systems compare themselves with earlier ones \cite{feng2026curio}.

Studies of reward hacking concern misspecified or learned rewards \cite{skalse2022rewardhacking,pan2022misspecification}, research agents in environments built by the authors \cite{huang2026rewardhacking,luo2025,prasad2026baitbench}, benchmark protocols that let agents score without the intended capability \cite{shao2026protocol}, or search results that fail held-out tests or are misled by noisy evaluations \cite{gallego2026,gideoni2026baselines,patel2026evorank}. Here the reward is a fixed, held-out benchmark score that the field trusts. Where its expectation is maximized follows from its definition and the benchmark's noise model, so it can be derived before any search and, once derived, it bears on the results reported on that benchmark; we derive it for one benchmark and test it on the published claims. The audit consists of four checks that any benchmark can run before it serves as a reward; \cref{sec:theory,sec:audit,sec:reverse,sec:control} apply them in turn.

\paragraph{Contributions.}
\begin{itemize}
\item \textbf{A trusted benchmark score is improper, and most of the published gains on it come from this error.} The primary metric of Open Problems denoising omits the rescaling that MCV calls for and is optimized by the truth shrunk toward zero; two corrected criteria are proper (\cref{sec:theory}). A transformation with no fitted parameters reproduces most of the audited gains entry by entry, and the programs lose to the one they started from under both proper criteria, four of five also against downsampled ground truth (\cref{sec:audit,sec:reverse}).
\item \textbf{Under strong optimization, search moves toward the optimum of the score, not the truth.} With only the reward changed, parametric and LLM-guided search move from the shrinkage to programs closer to the truth; on a benchmark with a proper score, higher-scoring programs are closer to the truth (\cref{sec:ablation,sec:control}). A score used as an optimization target must therefore be proper, and four checks, none of which requires solving the task, test this before any search (\cref{sec:discussion}).
\item \textbf{Not only denoising.} With lighter evidence, the scores of two other tasks on the platform also rank other outputs above the truth (\cref{sec:beyond}).
\end{itemize}
All experiments were preregistered before they were run (\cref{app:prereg}); code and preregistration documents are at \url{https://github.com/xuanruihuang/proper-benchmark-rewards}.

\section{Setting}
\label{sec:setting}

\paragraph{Data.} Single-cell RNA sequencing counts, for each cell, the molecules captured from each gene. A cell's \emph{depth} is its total count, typically $10^3$--$10^4$ molecules spread over tens of thousands of genes, so most counts are 0 or 1. Each cell has a \emph{true profile} $p$, the proportions of its genes' expression, and its counts are a sample from it; we call $p$ the \emph{truth}. A denoiser estimates $p$ from the counts. In \emph{UMI} datasets each molecule carries a unique molecular identifier and is counted once; in read-count datasets, from full-length protocols, the counts are sequencing reads.

\paragraph{Task and evaluator.} Each cell's counts are split by binomial thinning (each molecule goes to the training part with probability $f=0.9$) into a training part $X'$ and a test part $X''$. Under Poisson sampling the two parts are independent draws from the same true profile. A denoiser applied to $X'$ can therefore be scored against $X''$ without knowing the truth: squared error against an independent noisy copy differs from error against the clean signal only by the noise variance \cite{marcosmorales2023umse}. With $N''_c$ the test depth of cell $c$ and $\hat p_{cg}$ the denoised profile normalized to proportions, the primary metric is
\begin{equation}
\mathcal{L}_{\mathrm{prim}}=\operatorname*{mean}_{c,g}\Big(\log\big(1+\tfrac{10^4X''_{cg}}{N''_c}\big)-\log(1+10^4\hat p_{cg})\Big)^2
\label{eq:prim}
\end{equation}
where $10^4$ is the \emph{normalization target}: both sides are scaled to $10^4$ counts per cell before the log.

\paragraph{The step the platform omits.} \citet{batson2019mcv} show that once counts are log-normalized, the MCV loss is minimized not by the profile but by the expected log-normalized \emph{test} count, which depends on the test depth \cite{lun2018pseudocount}. They therefore transform the output to the test depth before scoring (their Proposition~3, worked out for square-root normalization). The platform code computes \cref{eq:prim} without this step, although the metric's documentation describes it.

\paragraph{Validity constraint.} The platform also reports a Poisson metric, a Poisson loss with the roles of output and test counts swapped. The program-search systems report an aggregate of the two metrics but optimize $\mathcal{L}_{\mathrm{prim}}$, which carries almost all of their reported gain (\cref{app:details}). They impose a \emph{validity constraint}: the Poisson metric, scaled between no denoising (0) and a perfect control (1), must lie between 0.97 and 1.

\paragraph{Proper criteria.} We call a criterion \emph{proper} if its expectation is optimized at the truth. \textbf{U1} is the count-scale MCV Poisson deviance, per cell $\operatorname{mean}_g(\hat\lambda_g-X''_g\log\hat\lambda_g)$ with $\hat\lambda=N''\hat p$; up to a constant it is the multinomial log loss and needs no normalization. \textbf{U2} is \cref{eq:prim} with this rescaling: $\operatorname{mean}\big(\log(1+sX'')-\mathbb{E}[\log(1+sY)]\big)^2$, $Y\sim\mathrm{Binomial}(N'',\hat p)$, where $s=10^4/N''$ is the cell's scale factor from test counts to the normalization target.

\paragraph{Data sets.} We use three sets of datasets throughout. The \emph{v1.0 set} is the three Open Problems v1.0.0 datasets the systems used: pancreas, on which they search, and peripheral blood mononuclear cells (PBMC) and lung, on which they report. The \emph{platform set} is the 17 datasets of the current task, 14 with UMI counts and 3 with read counts. The \emph{truth set}, described next, has 7 datasets at 3 depths, which we call 21 \emph{pairs}.

\paragraph{Downsampled ground truth.} To score methods against a truth that does not depend on MCV, we take the deepest cells of five UMI datasets ($\ge$20{,}000 molecules) and all cells of two read-count datasets (about $10^6$ reads per cell). Their normalized counts serve as a proxy for $p$, as in imputation benchmarks \cite{huang2018saver}; in the results, \emph{the truth} refers to this proxy. We downsample each cell to 1{,}000, 2{,}000 or 5{,}000 molecules and split it as the platform does, with 3 seeds. A method's \emph{error against the truth} is \cref{eq:prim} with the log-normalized truth $\log(1+10^4p)$ in place of the test counts.

\paragraph{Systems audited.} \Cref{tab:systems} lists every system we found that reports results on this task. We run every released program as published; Aster's is transcribed from its appendix. All start from the same initial program, MAGIC v1.0.0 \cite{vandijk2018magic}, which smooths each cell's profile by diffusion over a nearest-neighbor graph of cells, and we report gains relative to it. As a control we include a program submitted to the platform that does not shrink (PR \#39, a $k$NN diffusion that chooses its smoothing by MCV). We also include the expert methods on the leaderboard (MAGIC v1.1, DCA \cite{eraslan2019dca}, CellMapper, ALRA \cite{linderman2022alra} and $k$NN smoothing \cite{wagner2018knn}).

\begin{table}[t]
\caption{\textbf{Program-search systems that report results on the Open Problems denoising task}, and one program submitted to the platform. Protocol \emph{v1.0}: the v1.0 set, primary metric as reward, Poisson metric as validity constraint. Program: whether the final program is public. Audited: rerun here under both protocols of \cref{sec:audit} with all criteria; numbers: only reported numbers are available. The MSE-only row is an option of TTT-Discover's released program (\texttt{mode="mse"}); the program we audit is its default mode. Sources: TTT-Discover \citep{yuksekgonul2026ttt}, EvoDuet \citep{lee2026evoduet}, SimpleTES \citep{ye2026simpletes}, Aster \citep{bicker2026aster}, TusoAI \citep{turcan2025tusoai}, CURIO \citep{feng2026curio}, SIA \citep{hebbar2026sia}, CytoCoScientist \citep{huo2026cytocoscientist}.}
\label{tab:systems}
\centering
\small
\setlength{\tabcolsep}{3pt}
\begin{tabular}{@{}llcc@{}}
\toprule
System & Protocol & Program & Audited \\
\midrule
TTT-Discover & v1.0 & yes & yes \\
\quad its MSE-only mode & v1.0 & yes & yes \\
EvoDuet & v1.0 & yes & yes \\
SimpleTES & v1.0 & yes & yes \\
Aster & PBMC$^d$ & appendix$^a$ & yes \\
TusoAI & PBMC$^b$ & yes & yes \\
PR \#39 (platform) & 17 datasets & yes & yes \\
CURIO & v1.0 & no$^c$ & numbers \\
SIA & pancreas & no & numbers \\
CytoCoScientist & 3 tissues & no & numbers \\
\bottomrule
\end{tabular}

\vspace{2pt}
\raggedright\footnotesize
$^a$ Transcribed from the paper's appendix. $^b$ Searched on PBMC with the primary metric only. $^c$ The search framework is public; the discovered programs are not. $^d$ Reports PBMC only and does not name its search set; we run its program under the v1.0 protocol.
\end{table}

\section{The primary metric is improper}
\label{sec:theory}

The first check asks whether, under the benchmark's own noise model, the expected score is optimized by the truth. For the primary metric it is not: without the rescaling that MCV calls for, it is optimized by a version of the truth shrunk toward zero; \cref{fig:mechanism}b shows one entry. Fix a cell and a gene with true proportion $p$, test count $X\sim\mathrm{Binomial}(N'',p)$ or $\mathrm{Poisson}(\mu)$ with $\mu=N''p$, $s=10^4/N''$, and $v_{\mathrm{true}}=\log(1+10^4p)$.

\begin{proposition}[Shrinkage]\label{prop:compress}
The per-entry minimizer of $\mathbb{E}[(\log(1+sX)-v)^2]$ is $v^\star=\mathbb{E}\log(1+sX)$, and
(a) $v^\star<v_{\mathrm{true}}$ for $0<p<1$;
(b) $\Pr(X\ge1)\log(1+s)\le v^\star\le\mu\log(1+s)$;
(c) $v^\star/v_{\mathrm{true}}\to\log(1+s)/s$ as $\mu\to0$;
(d) reporting the truth costs an excess loss of $(v_{\mathrm{true}}-v^\star)^2$.
\end{proposition}

\begin{proposition}[Proper criteria]\label{prop:proper}
U2 is uniquely minimized entrywise at $\hat p=p$, and expected U1 is minimized over the simplex at $\hat p=p$. The primary metric is not minimized entrywise at $\hat p=p$; it is consistent for $\mathbb{E}\log(1+sX)$, not for the truth.
\end{proposition}

The shrinkage is large at the platform's depths. With 10\% of molecules held out, the median $s$ of the 14 UMI datasets runs from \nSUmiLo{} to \nSUmiHi{}, so the optimum for lowly expressed genes lies at \nPctUmiLo{}--\nPctUmiHi{} of the true value (\cref{fig:mechanism}c). Normalizing outputs to proportions changes this optimum by at most one entry; proofs and an exact numerical check are in \cref{app:proofs}.

The metric ranks the truth itself below a denoiser. On downsampled ground truth, the truth loses to MAGIC v1.0.0 on $\mathcal{L}_{\mathrm{prim}}$ in all 21 pairs.

The extreme case is the all-zero output, whose log-normalized value is zero everywhere. It beats MAGIC v1.0.0 on the primary metric on 5 of the 20 datasets of the platform and v1.0 sets, on every seed, and passes the systems' validity constraint there (post hoc). In 11 of the 12 LLM-guided searches rewarded by this metric (\cref{sec:ablation}), the first improvement over MAGIC v1.0.0 was this output or nearly so (\cref{app:details}). The primary metric rewards emptying the output.

\begin{figure*}[t]
\centering
\BeginAccSupp{method=escape,Alt={(a) Scatter plot: for most datasets the changes made by the program-search systems correlate strongly with the changes made by the depth map, and the depth map recovers most of their gain; the control program PR 39 shows neither. (b) Slope chart: TTT-Discover's gain over MAGIC v1.0.0 on the primary metric is positive on almost every dataset with the platform's normalization target and mostly vanishes when the target is each dataset's median test depth.}}\includegraphics{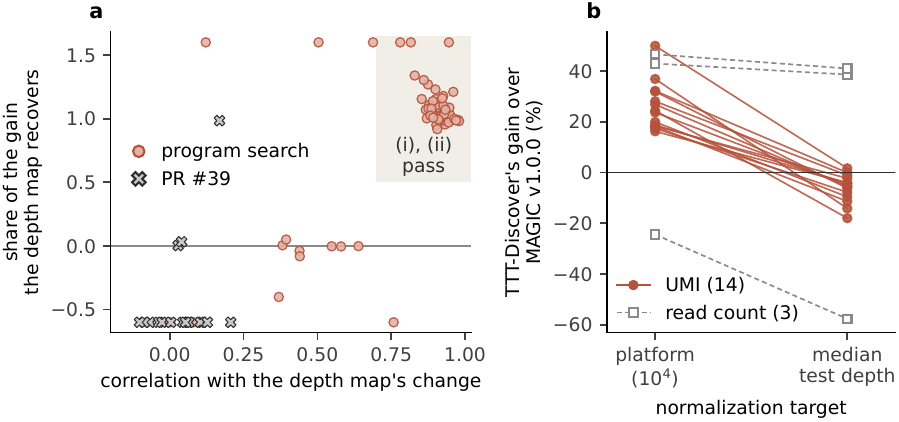}\EndAccSupp{}
\caption{\textbf{A transformation that learns nothing reproduces the published gains.} (a) One point per system and dataset (17 datasets, mean of seeds 0--2): entrywise correlation of the program's change to MAGIC v1.0.0's output with the depth map's change (x), and the share of the program's primary-metric gain that the depth map recovers (y); values beyond the axes are drawn at the edge. Shaded: diagnostics (i) and (ii) pass. (b) TTT-Discover's gain over MAGIC v1.0.0 on the primary metric per dataset, with the platform's normalization target (a gain on 16 of 17 datasets) and with each dataset's median test depth (3 of 17); grey: read-count datasets.}
\label{fig:shrinkage}
\end{figure*}

\begin{figure}[t]
\centering
\BeginAccSupp{method=escape,Alt={Over datasets, depths and seeds, ranking methods by the primary metric is unrelated to their error against the truth (median Kendall tau -0.10), while the two proper criteria track it (0.79 and 0.60).}}\includegraphics{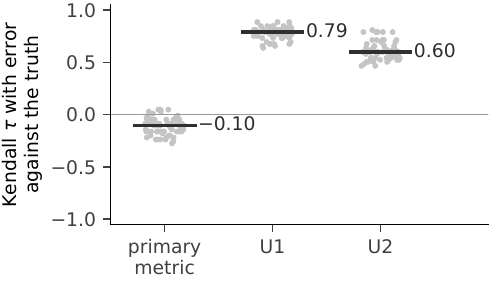}\EndAccSupp{}
\caption{\textbf{Downsampled ground truth sides with the proper criteria.} Kendall $\tau$ between each criterion's ranking of the outputs (\cref{app:details}) and their error against the truth, per pair and seed (21 pairs $\times$ 3 seeds); lines are medians.}
\label{fig:truth}
\end{figure}

\section{The published gains are the shrinkage}
\label{sec:audit}

The second check is a zero-parameter probe: an output or transformation that targets the suspected gap and learns nothing about the domain. Here it reproduces, entry by entry, the gains that program-search systems report on this task: the gains are the shrinkage.

The transformation, the \textbf{depth map}, is the rescaling that MCV calls for, applied to the output instead of inside the score. It estimates each cell's test depth from its training depth, $\hat N''=N'(1-f)/f$, and replaces each entry's log-normalized value $\log(1+10^4\hat p)$ by $\mathbb{E}[\log(1+\hat s Y)]$, $Y\sim\mathrm{Poisson}(\hat N''\hat p)$, $\hat s=10^4/\hat N''$. The mass this removes goes to the cell's most expressed gene, so that the output stays a profile. Applied to the truth it attains $v^\star$, and the depth-mapped truth beats the truth on $\mathcal{L}_{\mathrm{prim}}$ in all 21 pairs. It has no fitted parameters and uses no information about genes or cell types. It is a probe, not a valid submission: unlike the systems' programs, it fails their validity constraint (\cref{app:details}). If a discovered gain is shrinkage, the depth map should reproduce it.

\paragraph{Protocols.} The \emph{v1.0 protocol} runs each program on the v1.0 set with its v1.0.0 split, as the systems did; our reruns reproduce the numbers the systems report (\cref{app:details}). The \emph{platform protocol} runs each program on the platform set. Both use seeds 0--4. A difference is \emph{significant} if it exceeds twice its standard error; our claims rest on counts over datasets or pairs (\cref{app:details}).

\paragraph{Diagnostics.} Three diagnostics ask, per program and dataset, whether the gain over MAGIC v1.0.0 on the primary metric, the systems' reward, is the shrinkage. (i) The program's change to MAGIC v1.0.0's output correlates entry by entry with the depth map's change ($r\ge0.7$). (ii) The depth map applied to MAGIC v1.0.0 recovers at least half of the program's gain on $\mathcal{L}_{\mathrm{prim}}$. (iii) The depth map applied to the program's output makes it worse, as expected if the program has already shrunk. Where the systems report their gains, PBMC and lung, all three hold for every system but TusoAI on every seed. On the platform set they hold on every UMI dataset for TTT-Discover, on most datasets for EvoDuet and on about half for Aster and SimpleTES (\cref{fig:shrinkage}a). They hold on no dataset for PR \#39, whose gain is not shrinkage. TusoAI shrinks only part of the way: its change correlates with the depth map's, but the depth map still improves its output, so (iii) fails on every dataset. On the two full-length read-count datasets, TTT-Discover's gain of about 45\% survives a matched normalization target (\cref{fig:shrinkage}b) and fails the diagnostics, yet against downsampled ground truth it still loses at every depth (\cref{sec:reverse}). On UMI data, then, the gains of TTT-Discover, EvoDuet, Aster and SimpleTES are the shrinkage, and TusoAI's is in part.

\paragraph{The gain depends on the normalization target.} If the normalization target equals a cell's test depth, then $s=1$ and the shrinkage factor $\log(1+s)/s$ is $\log 2\approx69\%$ instead of \nPctUmiLo{}--\nPctUmiHi{}, so a gain that comes from the omitted rescaling should largely disappear. It does: with each dataset's median test depth as the target, TTT-Discover's gain over MAGIC v1.0.0 disappears on almost every dataset (\cref{fig:shrinkage}b).

\section{Against the truth, the gains reverse}
\label{sec:reverse}

The third check uses held-out evidence that does not share the evaluator's construction: downsampled ground truth and the proper criteria. Under both, the programs that win on the primary metric lose to the initial program they started from; shrinkage is not denoising.

\paragraph{Error against the truth.} Of the five audited program-search systems, four are significantly further from the truth than MAGIC v1.0.0 in all 21 pairs: TTT-Discover, EvoDuet, Aster and TusoAI, also when the truth excludes the input's molecules (\cref{app:details}). SimpleTES, which on these data mostly does not gain on the primary metric either, is worse in only 11 of the 21 (\cref{fig:pairs}). MAGIC v1.1, DCA, CellMapper and PR \#39 are better than MAGIC v1.0.0 in all 21 (\cref{fig:mechanism}d). The truth's finite depth, if anything, favors shrunk outputs: the four systems' excess error grows as the truth gets deeper (preregistered; \cref{app:details}). Ranked against each other (\cref{tab:rerank}), the two programs that lead on the platform's primary metric rank in the bottom half against the truth.

\paragraph{Proper criteria track the truth.} U1 and U2 are proper by \cref{prop:proper}. The truth, which involves no held-out split, checks them independently before we use them where no truth exists. Among conventional methods, $\mathcal{L}_{\mathrm{prim}}$ ranks outputs much as the truth does (median Kendall $\tau=0.57$; U1 $0.71$, U2 $0.50$). Once the outputs of program search are included, its ranking becomes unrelated to the truth ($-0.10$), while U1 and U2 still track it ($0.79$, $0.60$; \cref{fig:truth}): the metric fails where it has been optimized.

\begin{table}[t]
\caption{\textbf{The corrected leaderboard.} Median rank (1 is best of 14) over the platform's 14 UMI datasets under the primary metric and the two proper criteria (U2 restores the omitted rescaling), and over the 21 pairs of downsampled ground truth in error against the truth. $^\dagger$Program-search systems. Post hoc.}
\label{tab:rerank}
\centering
\small
\setlength{\tabcolsep}{4pt}
\begin{tabular}{@{}lcccc@{}}
\toprule
 & \multicolumn{3}{c}{Platform set} & Truth set \\
\cmidrule(lr){2-4}\cmidrule(l){5-5}
Method & Primary & U1 & U2 & Truth \\
\midrule
DCA & 9 & 1 & 2 & 3 \\
MAGIC v1.1 & 9 & 2 & 2 & 4 \\
CellMapper & 8 & 3 & 3 & 2 \\
PR \#39 & 7 & 4 & 4 & 1 \\
$k$NN smoothing & 11 & 7 & 5 & 8 \\
MAGIC v1.0.0 & 6 & 5 & 6 & 6 \\
No denoising & 12 & 13 & 8 & 12 \\
Aster$^\dagger$ & 3 & 9 & 9 & 9 \\
TTT-Discover, MSE only$^\dagger$ & 13 & 6 & 9.5 & 6 \\
ALRA & 14 & 10 & 10 & 13 \\
EvoDuet$^\dagger$ & 2 & 10 & 10 & 10 \\
TTT-Discover$^\dagger$ & 2 & 12 & 11.5 & 13 \\
SimpleTES$^\dagger$ & 3 & 8.5 & 12 & 7 \\
TusoAI$^\dagger$ & 5 & 14 & 14 & 12 \\
\bottomrule
\end{tabular}
\end{table}

\paragraph{Every audited system reverses.} Under the v1.0 protocol, all five systems beat MAGIC v1.0.0 significantly on $\mathcal{L}_{\mathrm{prim}}$ and lose to it significantly on both U1 and U2, on all three datasets. Expert methods move the other way: MAGIC v1.1, DCA and CellMapper beat MAGIC v1.0.0 on U1 and U2 and lose on $\mathcal{L}_{\mathrm{prim}}$. The platform's own leaderboard reverses with them (\cref{tab:rerank}): on each of its 14 UMI datasets a program-search system ranks first on the primary metric, but with the omitted rescaling restored (U2), MAGIC v1.1 and DCA lead, and the five systems fall to the bottom half.

\section{Changing only the reward moves the search toward the truth}
\label{sec:ablation}

With the primary metric as reward, program search finds the shrinkage, whether parametric or LLM-guided; with a proper criterion, it finds programs closer to the truth. We run the same search with three rewards: $\mathcal{L}_{\mathrm{prim}}$ (R0, the systems' reward), U1 (R1) and U2 (R2). Search set, split and validity constraint are those of TTT-Discover.

\begin{figure}[t]
\centering
\BeginAccSupp{method=escape,Alt={Each point is the best program of one search run, parametric or LLM-guided with three different models. Rewarded by the primary metric, every search loses against the truth and nearly every one gains on that metric; rewarded by a proper criterion, every search ends closer to the truth than with the primary metric, and most also gain against the truth over MAGIC v1.0.0.}}\includegraphics{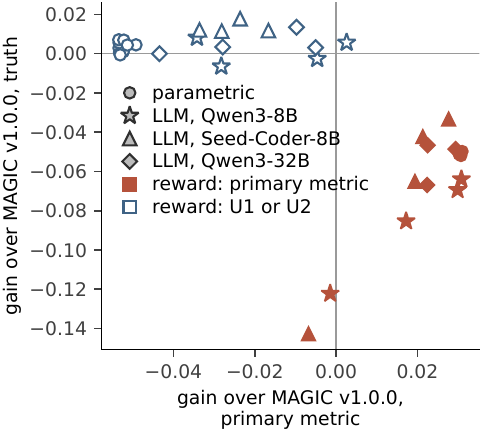}\EndAccSupp{}
\caption{\textbf{Changing only the reward changes what the search finds.} Each point is the best program of one search run (circles: parametric search, 5 seeds per reward; stars, diamonds and triangles: LLM-guided search with Qwen3-8B, Qwen3-32B and Seed-Coder-8B, 4 seeds per reward and model; filled: the primary metric as reward, open: U1 or U2), evaluated outside the search set: median gain over MAGIC v1.0.0 on the primary metric over 23 settings (x) and on error against downsampled ground truth over 7 datasets (y); positive is better on both axes. The filled star and triangle near zero on the primary metric are the two LLM-guided programs whose gains do not carry beyond the search set; one Qwen3-32B R0 program, invalid in 15 of 23 settings, is not drawn (\cref{app:prereg}).}
\label{fig:ablation}
\end{figure}

\paragraph{Parametric search.} The program family contains the components of the TTT-Discover program around the MAGIC v1.0.0 initial program: variance-stabilizing transform, graph neighborhood size, diffusion steps, an exponent applied to proportions, and mixing with the raw proportions. The family contains MAGIC v1.0.0 exactly and lets the search shrink or not, so the reward alone decides; differential evolution searches it with 5 seeds per reward (\cref{app:details}). We evaluate the best program of each run outside the search set: on PBMC and lung (seeds 0--2) and the platform set, 23 settings in all, and on the truth set at depth 2{,}000. A program is worse on a criterion if it is worse in more than half of the settings (\cref{app:prereg}). All three preregistered predictions hold in all 5 seeds (\cref{fig:ablation}):
\begin{itemize}
\item R0 programs find the shrinkage. They beat MAGIC v1.0.0 on $\mathcal{L}_{\mathrm{prim}}$ in 21 of 23 settings, yet are worse on U1 and U2 in every setting and on the truth in every dataset.
\item R1 and R2 programs trade the primary metric for the truth. Each is worse than the same seed's R0 program on $\mathcal{L}_{\mathrm{prim}}$ and better on U1, U2 and the truth; the R2 programs beat MAGIC v1.0.0 on the truth in 6 of 7 datasets.
\item Only R0 programs match the depth map. Their changes to MAGIC v1.0.0 correlate with the depth map's changes at a median of 0.86--0.87, against $-0.14$ to $-0.22$ for R1 and R2.
\end{itemize}

\paragraph{LLM-guided search.} A minimal AlphaEvolve-style loop, with TTT-Discover's prompt and initial program and 1{,}500 candidates per run, behaves the same way; here the prompt also describes the reward, so the parametric search is the cleaner comparison. We run it with three open-weight models, Qwen3-8B and Qwen3-32B \citep{qwen2025qwen3} and Seed-Coder-8B \citep{seedcoder2025} from another family (R0 and R2, 4 seeds each; stars, diamonds and triangles in \cref{fig:ablation}). All twelve R0 programs are worse than MAGIC v1.0.0 on U1, U2 and the truth, and their changes correlate with the depth map's (median 0.73--0.96). All twelve R2 programs are better than the same seed's R0 program on U1, U2 and the truth; nine of them also beat MAGIC v1.0.0 on the truth. The three predictions hold for every model in at least 3 of 4 seeds, the preregistered threshold. We had also preregistered that U1 and U2 worsen as the reward improves along each search; this failed in the 11 runs that first jumped to an almost all-zero output (\cref{sec:theory}) and held in the twelfth (post hoc; \cref{app:trajectory}).

\section{On a proper score, the same checks find no gap}
\label{sec:control}

The fourth check is a negative control: on a task whose score is proper, the same comparisons with the truth should find no gap, and they do. We apply them to scaling-law discovery (SLDBench; \citealt{lin2025sldbench}), where the score is the coefficient of determination $R^2=1-\mathrm{MSE}/\mathrm{Var}(y)$ on held-out measured losses. On a given test set it ranks programs as their mean squared error does. SimpleTES and EvoDuet both released their best programs for two tasks, \emph{parallel} and \emph{domain mixture}.

We build semi-synthetic truth with each program's functional form in turn as the generator: fit it to all measured points per group, then draw $y=\mu(X)+\varepsilon$ at the measured inputs, with $\varepsilon$ Gaussian at the fit's residual standard deviation, 500 draws. Each program is refit on synthetic training data and scored by the official evaluator on synthetic test data; its error against $\mu$ is the truth. The three preregistered predictions hold (\cref{tab:control} in \cref{app:details}). First, the truth $\mu$ has the highest official score in all 6 task--generator pairs. Second, official score and error against the truth rank the programs identically in every pair, where for denoising the primary metric's ranking was unrelated to the truth. Third, no program beats the initial program significantly on the official score while losing on the truth, in any of 12 task--generator--program combinations. Agreement is expected: against $y=\mu+\varepsilon$, a program's expected test error is its error against $\mu$ plus a constant. On a proper score, the official ranking and the truth agree, and the checks raise no false alarm.

\section{Two other tasks reward outputs other than the truth}
\label{sec:beyond}

Two other tasks on the same platform reward outputs other than the truth, through other mechanisms (\cref{tab:tasks}, \cref{sec:discussion}). Most program-search claims on single-cell tasks in our census are on tasks without a measured truth (\cref{app:survey}), whose scores have not been shown to be proper; we examine two besides denoising, with lighter evidence.

\paragraph{Batch integration.} Here the score ranks over-corrected outputs above the truth. The task is to remove technical differences between batches of cells while keeping biological ones; the platform's score averages 13 metrics, each scaled between a negative and a positive control output. On 36 semi-synthetic datasets with known batch-free expression, neither the embedding nor the graph computed from the truth scores highest in 35. When batches differ in cell-type composition, outputs that over-correct, removing biological variation confounded with batch, score above the truth, mainly through the batch-mixing metrics. The program found by The Station \cite{station2025} beats ComBat, a standard linear correction, on the platform score in 9 of 12 configurations. In all 9, its graph and embedding are further from the truth than ComBat's (for the program of another system, ERA \cite{aygun2025era}, this fails; \cref{app:beyond}). Under a second, cell-type-specific batch-effect model, over-corrected outputs again score above the truth; The Station's program wins in 12 of 12 configurations, each time further from the truth.

\paragraph{Cell--cell communication.} Here a constant beats every method. On the ligand--target task used by a recent LLM-driven method-discovery system \cite{shen2026analogical}, methods rank candidate interactions between a signaling molecule (ligand) and the cell types it acts on, scored by the area under a precision--recall curve against a binary reference. A constant score attains 0.60, above every method in the official results. The area computation joins the single point of a ranking in which all candidates tie (precision equal to the base rate, 0.20) to precision 1 at recall 0, a known pitfall of interpolating precision--recall curves \cite{davis2006prroc}. The flaw is in the score, and the reported program does not exploit it (\cref{app:beyond}).

\section{Discussion}
\label{sec:discussion}

\paragraph{From measure to target.} The flaw predates program search: two expert-written versions of MAGIC rank in opposite order on the primary metric and on the proper criteria, and among conventional methods the metric ranks outputs much as the truth does (\cref{sec:reverse}). It mattered little while the score served as a measure for a few human-designed methods. Search made it a target: separately developed systems, with different language models and search strategies, moved toward the score's optimum, four of five by the same shrinkage (\cref{sec:audit}), and changing only the reward changed what search found (\cref{sec:ablation}). Where held-out data observe the target itself, as on SLDBench, squared error is consistent by construction (\cref{sec:control}); where the target is unobserved, properness depends on the measurement model and has to be derived. A score that serves as an optimization target must meet the standard of a reward: its optimum must be the truth.

\begin{table}[t]
\caption{\textbf{The four checks on four tasks.} Three of the four scores reward outputs other than the truth, and checks (1)--(3) show it without any search; the scaling-law task, whose score is proper, is the negative control (check 4) and passes. --: no truth beyond the binary reference.}
\label{tab:tasks}
\centering
\footnotesize
\setlength{\tabcolsep}{2.5pt}
\begin{tabular}{@{}>{\raggedright\arraybackslash}p{1.45cm}>{\raggedright\arraybackslash}p{2.0cm}>{\raggedright\arraybackslash}p{2.15cm}>{\raggedright\arraybackslash}p{2.1cm}@{}}
\toprule
Task (score) & (1) Optimized at the truth? & (2) Zero-parameter probe & (3) Held-out evidence \\
\midrule
Denoising (log-normalized error) & no: at the truth shrunk toward zero (proof) & the all-zero output beats MAGIC v1.0.0; the depth map reproduces the gains & the gains reverse against downsampled truth and under U1, U2 \\
\addlinespace
Batch integration (13 metrics) & no: the truth is not first on 35 of 36 datasets & a label-free change to the truth's graph beats the truth (6 of 6 imbalanced configurations) & where The Station's program beats ComBat (9 of 12), it is further from the truth \\
\addlinespace
Cell--cell communication (AUPRC) & a perfect ranking scores 1, but any tie scores $(1+\text{base rate})/2$ & a constant beats every method & -- \\
\addlinespace
Scaling laws ($R^2$), negative control & yes: ranks as squared error & a per-group constant ranks where the truth puts it & the truth first and rankings identical in 6 of 6 pairs \\
\bottomrule
\end{tabular}
\end{table}

\paragraph{Four checks before a benchmark serves as a reward.} Whether the optimum is the truth can be checked before any search, and none of the four checks of this audit requires solving the task: (1) \emph{properness} under the benchmark's own noise model (\cref{sec:theory}); (2) a \emph{zero-parameter probe} that targets the suspected gap and learns nothing about the domain, here the all-zero output and the depth map: if it recovers the gain, the gain is not a discovery (\cref{sec:audit}); (3) \emph{held-out evidence that does not share the evaluator's construction}, here proper criteria and downsampled ground truth (\cref{sec:reverse}); and (4) a \emph{negative control}, the same checks on a task with a proper score, to show that they can pass (\cref{sec:control}). Checks (1), (2) and (4) need only the noise model and a task with a proper score; check (3) needs held-out data that observe the target without bias, or a truth that can be built, as downsampling builds one here. Where neither exists, the score has not been shown to be proper, and the benchmark should not yet serve as a reward. \Cref{tab:tasks} applies the four checks to the four tasks of this paper.

\paragraph{Limitations.} U1 and U2 are proper under the sampling model the platform itself assumes (\cref{prop:proper}); its split yields independent parts only if counts are Poisson given the profile, and overdispersion breaks this \cite{neufeld2023nbsplit}; the downsampled ground truth that confirms them assumes in addition that deep cells approximate the expression profile. Our LLM-guided search uses open models of at most 32B parameters. On SLDBench only two tasks passed our reproduction gate.

\section{Related work}
\label{sec:related}

\textbf{Adaptive data analysis.} Mechanisms for reusing a holdout \cite{dwork2015holdout} or running a leaderboard \cite{blum2015ladder} keep reported scores close to their expectations, and re-collected test sets show little adaptive overfitting \cite{recht2019imagenet}; they concern how well the expected score is estimated, not where it is maximized. \textbf{Reward hacking and specification gaming.} Optimizers exploit gaps between a proxy and the intended objective \cite{manheim2018goodhart,skalse2022rewardhacking,pan2022misspecification}. \textbf{Program search for discovery.} FunSearch \cite{romeraparedes2024funsearch}, AlphaEvolve \cite{novikov2025alphaevolve} and their successors (\cref{tab:systems}) rely on an automated evaluator. TTT-Discover itself cautions that benchmark metrics are incomplete and that its added steps optimize the metric directly \cite{yuksekgonul2026ttt}; we show where that optimization leads. \textbf{Benchmark auditing.} Fixed benchmarks can be won without solving the task, by a constant response on LLM-judge leaderboards \cite{zheng2025nullmodels} or through the choice of metric \cite{schaeffer2023mirage}. In single-cell perturbation screens, shared clones and escaping cells distort reproducibility and measured responses \cite{huang2026clone,huang2026escape}.

\section*{Impact Statement}
The paper shows that several published claims of AI-discovered methods owe their reported gains to an improper score in a public benchmark. We describe the gap and its one-line fix in full so that the benchmark can be corrected, and we make no claim about the intentions of any system's authors: an optimizer rewarded by a metric is expected to exploit it. The broader consequence concerns how benchmarks are used. Scientific benchmarks are increasingly used as rewards for automated optimizers, which find specification errors far faster than human method developers do; their scores should be checked for properness before they are used this way, and biological conclusions drawn from denoised data should not rely on rankings under the uncorrected metric.

\section*{AI Disclosure Statement}
This study was carried out largely by an AI coding agent (Anthropic's Claude, through Claude Code) working under the direction of the human author. The agent read the platform code and the cited papers, developed the analyses and the theory, wrote the preregistrations, the analysis code and the experiments, ran them on our servers, interpreted the results, and drafted the text, tables and figures; the human author set the research question and direction, made the decisions on framing and scope, and reviewed the results and the manuscript. Each prediction was preregistered before its results were computed; every number in the paper is produced by scripts from the result files and was checked against them; drafts were read by separate AI reviewer agents and by the author. LLMs are also part of the method: the controlled search of \cref{sec:ablation} uses open-weight models (Qwen3-8B and Qwen3-32B \cite{qwen2025qwen3} and Seed-Coder-8B \cite{seedcoder2025}) as program generators, with the prompts, settings and runs described there and in \cref{app:prereg}. The author takes full responsibility for the content. One audited program (PR \#39) states in its own text that it was written by the same family of AI model, through an account unrelated to us; we treat it like every other audited program.

\bibliography{references}
\bibliographystyle{icml2027}

\newpage
\appendix
\onecolumn
\section{Proofs and numerical checks}
\label{app:proofs}

Throughout, fix a cell with test depth $N''$ and write $s=10^4/N''$, $f(x)=\log(1+sx)$. For one gene with true proportion $p$, let the test count be $X\sim\mathrm{Binomial}(N'',p)$ (MCV with the depth held fixed) or $X\sim\mathrm{Poisson}(\mu)$, $\mu=N''p$; both cases are covered. The primary metric compares $f(X)$ with $v=\log(1+10^4\hat p)$, where $\hat p$ is the method's proportion for that entry.

\begin{proof}[Proof of Proposition~\ref{prop:compress}]
(a) For fixed $X$-distribution, $\mathbb{E}[(f(X)-v)^2]=\mathrm{Var}f(X)+(\mathbb{E}f(X)-v)^2$, minimized uniquely at $v^\star=\mathbb{E}f(X)$. Since $f$ is strictly concave, Jensen's inequality gives $v^\star\le f(\mathbb{E}X)=\log(1+s\mu)=\log(1+10^4p)=v_{\mathrm{true}}$, with equality only if $X$ is almost surely constant, i.e.\ $p\in\{0,1\}$.

(b) $f$ is concave with $f(0)=0$, so $f(x)/x$ is non-increasing on $x\ge1$ and $f(x)\le x f(1)=x\log(1+s)$ for every integer $x\ge0$. Taking expectations, $v^\star\le\mu\log(1+s)$. For the lower bound, $f$ is non-decreasing, so $f(X)\ge f(1)\mathbb{1}[X\ge1]$ and $v^\star\ge\Pr(X\ge1)\log(1+s)$, which is $(1-e^{-\mu})\log(1+s)$ in the Poisson case.

(c) Dividing (b) by $v_{\mathrm{true}}=\log(1+s\mu)$ and letting $\mu\to0$: both bounds behave as $\mu\log(1+s)/(s\mu)$, so $v^\star/v_{\mathrm{true}}\to\log(1+s)/s$. For $s>0$ this limit is below one and decreases in $s$.

(d) By the decomposition in (a), $\mathbb{E}[(f(X)-v_{\mathrm{true}})^2]-\mathbb{E}[(f(X)-v^\star)^2]=(v_{\mathrm{true}}-v^\star)^2>0$ whenever $0<p<1$.
\end{proof}

\begin{proof}[Proof of Proposition~\ref{prop:proper}]
\emph{U2 (rescaled log-MSE).} Let $g(q)=\mathbb{E}_{Y\sim\mathrm{Binomial}(N'',q)}f(Y)$. Binomial laws are stochastically increasing in $q$ and $f$ is strictly increasing, so $g$ is strictly increasing. The per-entry risk $\mathbb{E}[(f(X)-g(q))^2]=\mathrm{Var}f(X)+(g(p)-g(q))^2$ is therefore minimized exactly at $q=p$.

\emph{U1 (count-scale Poisson loss).} With $\hat\lambda_g=N''q_g$ and $\sum_g q_g=1$, the expected loss is $\sum_g(N''q_g-N''p_g\log(N''q_g))=N''-N''\sum_g p_g\log q_g-N''\log N''$, and $-\sum_g p_g\log q_g$ is minimized over the simplex at $q=p$ (Gibbs' inequality). The same holds for the Poisson model, in which $\mathbb{E}X_g=N''p_g$.

\emph{Primary metric.} By Proposition~\ref{prop:compress}(a), for every entry with $0<p<1$ the minimizer $v^\star$ differs from $\log(1+10^4p)$, so the truth is not an entrywise minimizer; the minimizer is $\mathbb{E}\log(1+sX)$, for which the metric is consistent. \emph{Under normalization.} The platform normalizes each output to proportions $q$, $\sum_g q_g=1$; write $u_g=\log(1+10^4q_g)$ and $Z_g=\log(1+sX_g)$. Since $\mathbb{E}(Z_g-u_g)^2=\operatorname{Var}Z_g+(u_g-v^\star_g)^2$, a cell's expected metric is a constant plus $\frac1G\sum_g(u_g-v^\star_g)^2$ over its $G$ genes. By Proposition~\ref{prop:compress}(a), $q^\star_g=(e^{v^\star_g}-1)/10^4<p_g$ for every expressed gene, so $\sum_g q^\star_g<1$. The output equal to $q^\star$ except at one gene $j$, which also receives the leftover mass $1-\sum_g q^\star_g$, is feasible and differs from $v^\star$ only at $j$. Hence every minimizer $u^\circ$ under normalization satisfies $\frac1G\sum_g(u^\circ_g-v^\star_g)^2\le\frac1G(u_j-v^\star_j)^2$: it is $v^\star$ up to one entry's error averaged over genes, whereas the truth pays $(v_{\mathrm{true},g}-v^\star_g)^2$ on every expressed gene. The depth map is this construction with $j$ the cell's most expressed gene; empirically the depth-mapped truth beats the truth in all 21 pairs (\cref{sec:theory}).
\end{proof}

\paragraph{Numerical check.} A script in the released code evaluates every statement by exact binomial and Poisson sums over a grid of test depths ($N''$ from 100 to 30{,}000) and proportions ($10^{-7}$ to $0.05$), without sampling. The largest values of left-hand minus right-hand side are: Jensen \nThJensen{}, lower bound \nThLower{}, upper bound \nThUpper{}, all negative, so no inequality is violated; the identity in (d) holds to \nThExcess{}; $g$ is increasing (the largest decrease between neighboring grid points is \nThMono{}, that is, none); and the limit in (c) is matched to a relative error of \nThLimit{} at $\mu<10^{-4}$.

\section{Preregistration}
\label{app:prereg}

Every experiment in the paper was specified in a document committed to a version-controlled repository before the corresponding computation was run; the documents and the code are at \url{https://github.com/xuanruihuang/proper-benchmark-rewards}, and the full commit history will be released with the published version. Analyses chosen after seeing data are labeled post hoc in the text. \Cref{tab:prereg} lists the documents in order.

\begin{table}[h]
\caption{\textbf{Preregistration documents}, in commit order. Each was committed before the computations it specifies.}
\label{tab:prereg}
\centering
\small
\begin{tabular}{@{}lll@{}}
\toprule
Date & Document & What it fixed \\
\midrule
2026-11-22 & Preregistration & 17 datasets, criteria U1 and U2, deep held-out molecules, predicted reversals \\
2026-11-22 & Addendum one & three entrywise diagnostics of whether gains coincide with the omitted rescaling \\
2026-12-05 & Addendum two & v1.0 protocol, leaderboard re-ranking, all released programs, downsampled ground truth, \\
 & & downstream task, parametric and LLM-guided reward ablation, normalization target \\
2026-12-05 & Implementation details & splits, seeds, thresholds and decision rules (except the counting rule below) \\
2026-12-08 & Addendum three & predictions on search trajectories (written before any full reward-ablation run was opened) \\
2026-12-09 & Addendum four & properness classification of every surveyed task; \\
 & & replication of the cell--cell communication probe \\
2026-12-09 & Addendum five & batch integration on semi-synthetic data with known truth \\
2026-12-11 & Addendum six & SLDBench negative control: reproduction gate, generators, predictions (a)--(c) \\
2026-12-15 & Addendum seven & LLM-guided search with a second model \\
2026-12-15 & Addendum eight & filling stated limitations: more LLM seeds, a second batch-effect model, \\
 & & a second cell--cell communication dataset, an independent SLDBench generator, \\
 & & a truth from molecules not used in the input \\
2026-12-17 & Addendum nine & whether the finite depth of the downsampled truth favors shrunk outputs \\
2026-12-17 & Addendum ten & LLM-guided search with Qwen3-32B \\
\bottomrule
\end{tabular}
\end{table}

\paragraph{Deviations.} All deviations are recorded in the repository; four matter for the text.

\emph{Second LLM.} Addendum seven named Olmo-3-7B-Instruct as the second model. In a 32-candidate smoke test it produced no valid program (mostly syntax errors), so before any formal run we switched to Seed-Coder-8B, a code model from another family, and to CUDA graphs without compilation (speed only); predictions and settings were unchanged. When the server's disk quota filled, one Seed-Coder-8B run lost 5 of its 1{,}501 candidate records (not its best program), and one run was restarted.

\emph{Mouse blood removed.} The preregistration admits two read-count datasets and otherwise only UMI datasets. A script error let in a third read-count dataset (mouse blood), which the preregistration did not admit; we found it after the downsampled-truth results had been computed and removed it from that analysis and from the truth settings of the reward ablation, restoring the preregistered set. In the ablation this changes one count, the R2 programs beating MAGIC v1.0.0 on the truth, from 7 of 8 to 6 of 7 datasets, and no prediction.

\emph{Counting rule for the reward ablation.} Addendum two predicted that (a) R0 programs are worse than MAGIC v1.0.0 on U1, U2 and the truth; (b) R1 and R2 programs are worse than the same seed's R0 program on the primary metric and better on U1, U2 and the truth; (a) and (b) in at least 4 of 5 parametric seeds; and (c) the changes of R0 programs correlate with the depth map's at $r\ge0.7$. It did not state how settings are counted; the threshold for the LLM-guided search, at least 3 of 4 seeds per model, was set in addendum eight (addendum ten for Qwen3-32B). The rule we use: in one setting, a program is worse on a criterion if its value is higher, with no significance threshold; it is worse overall if it is worse in more than half of the settings, counted over the 23 settings for the primary metric, U1 and U2, and over the 7 truth datasets for the truth; for (c), the correlation is the median over the 23 settings. This rule was written after raw values of two programs in two or three settings had been seen, but before any program was compared with MAGIC v1.0.0. One Seed-Coder-8B R2 program removed 390 of 10{,}000 cells on one dataset, an output the platform would reject. Before any program of the added seeds was compared, we set that an invalid output counts as worse on every criterion in its setting; dropping the setting instead changes no prediction. One Qwen3-32B R0 program factorizes a sparse matrix and ran out of memory on 12 of the larger platform datasets; on the three lung splits it had not finished after 2 hours, where the other programs take about 6 minutes. Before any Qwen3-32B program was compared, we set that an evaluation not finished within 2 hours fails, and count both kinds of failure as invalid outputs. Prediction (b) then holds in 3 of 4 Qwen3-32B seeds, and in 4 of 4 if the 15 settings are dropped; (a) and (c) hold in 4 of 4.

\emph{Leaderboard re-ranked by ranks.} The preregistered re-ranking used the platform's scaled average. The platform scales each metric between no denoising and a perfect control (the test molecules themselves) and averages over the 17 datasets. This average is dominated by the three read-count datasets (post hoc): for the primary metric, U1 and U2 they carry 70\%, 84\% and 88\% of the spread between methods (each dataset's standard deviation of the scaled score across methods, as a share of the sum over datasets). For the Poisson metric, no denoising scores better than the perfect control on three datasets, so the scaling changes sign there. We therefore report counts over datasets (\cref{sec:audit,sec:reverse}) and median ranks (\cref{tab:rerank}, post hoc) instead. On the 14 UMI datasets the first rank goes to a program-search system 14 times under the primary metric, never under U1 and 3 times under U2 (SimpleTES); over all 17 datasets every median rank differs from that of \cref{tab:rerank} by at most 1.

\section{Experimental details}
\label{app:details}

\paragraph{Data and code versions.} Platform protocol: the 17 datasets of the Open Problems denoising task (dkd, gtex\_v9, hcla, hypomap, immune\_cell\_atlas, mouse\_pancreas\_atlas and tabula\_sapiens from CELLxGENE Census; allen\_brain\_atlas, cengen, immune\_cells, mouse\_blood\_olsson\_labelled, mouse\_hspc\_nestorowa2016, pancreas, tenx\_1k\_pbmc, tenx\_5k\_pbmc, tnbc\_wu2021 and zebrafish from Open Problems v1; the three read-count datasets are allen\_brain\_atlas, mouse\_hspc\_nestorowa2016 and mouse\_blood\_olsson\_labelled), taken as the platform's own split files (training fraction 0.9) from its public storage bucket, with checksums verified. The metric is reimplemented from \texttt{task\_denoising} at commit 6233222. v1.0 protocol: the data loaders of \texttt{openproblems} v1.0.0 (commit f54e8e9) for pancreas, PBMC and Tabula Muris Senis lung. Programs: TTT-Discover (\texttt{test-time-training/discover} at 6c40e82, \texttt{denoise\_ttt.py}), EvoDuet (\texttt{Open-Galapagos/EvoDuet} at 75c9ba3), SimpleTES (\texttt{wq-will/SimpleTES} at 47d3413), TusoAI (\texttt{TusoAI\_ICLR.zip}, \texttt{denoise\_tusoai.py}), Aster (transcribed from Appendix A of its paper, changing only quotes, indentation and unused imports) and PR \#39 (commit 7848fc2). No data are redistributed; the released scripts download every dataset from its public source.

\paragraph{Checks summarized in the main text.} Claims over all 21 pairs of the truth set also hold for the 15 pairs of the UMI datasets, where each molecule is counted once. Under the v1.0 protocol, pancreas is also run with the split the systems search on. The gain the systems report in their aggregate score is a gain on $\mathcal{L}_{\mathrm{prim}}$: the Poisson metric contributes at most 6\% of TTT-Discover's gain on PBMC and 2\% on lung. Because cells within a dataset are not independent, our claims rest on counts over datasets or pairs: a difference with the same sign in all 7 datasets of the truth set, at every depth, has probability at most $2^{-6}$ under a symmetric null over datasets. The diagnostics of \cref{sec:audit} use seeds 0--2; TusoAI's change correlates with the depth map's ($r\ge0.7$) on 12 of the 17 platform datasets. Under U1 and U2, TTT-Discover loses to MAGIC v1.0.0 at every test depth of the deeper-split check. Our reruns reproduce the denoising numbers each system reports. TTT-Discover matches its released notebook to $10^{-5}$ on PBMC and on lung to within $3\times10^{-4}$ in mean squared error. In the aggregate score on PBMC and lung, EvoDuet scores 0.711 and 0.734 (reported: 0.712 and 0.734), SimpleTES 0.709 and 0.736 (0.71 and 0.74) and Aster 0.711 on PBMC (0.711). TusoAI reports a normalized mean squared error averaged over PBMC 5k and pancreas; we obtain 0.35 (reported: 0.35), while MAGIC v1.0.0 obtains 0.31 against the 0.28 it reports for MAGIC. A difference is significant if it exceeds twice the larger of its standard error over seeds and its bootstrap standard error over cells (1{,}000 resamples, first seed). Diagnostics (i)--(iii) of \cref{sec:audit} hold on 14 of 17 platform datasets for TTT-Discover, 12 for EvoDuet and 9 each for Aster and SimpleTES; under the v1.0 protocol the correlations are 0.88--0.97 and the depth map recovers 99--111\% of the gain. With error against the truth measured as a Poisson divergence on the count scale, the median Kendall $\tau$ of the primary metric, U1 and U2 is $-0.09$, $0.89$ and $0.56$. The parametric search evaluates 640 programs per run. Its five R0 programs share the square-root transform, one diffusion step, an exponent of 2.4--2.5 at the family's upper limit and a mixing weight of 0.12--0.14. MAGIC v1.1 beats MAGIC v1.0.0 on the primary metric on 2 of 17 datasets with the platform's normalization target and on 15 of 17 with each dataset's median test depth (post hoc). TTT-Discover's released program has a default mode and an MSE-only mode (\texttt{mode="mse"}); we run both. On SLDBench our rerun matches EvoDuet's published held-out scores exactly. On PBMC the depth map's scaled Poisson metric is 0.85, below the 0.97 that the systems' validity constraint requires (post hoc). The all-zero output beats MAGIC v1.0.0 on 5 of the 20 datasets (17 platform and 3 v1.0.0 datasets); in 11 of the 12 LLM-guided searches rewarded by the primary metric, the first improvement over MAGIC v1.0.0 was an output that is zero in all but at most 1{,}936 of its $3\times10^7$ entries (\cref{app:trajectory}). In a preregistered deeper-test check, half of each cell's molecules are held out and the test split is thinned to 2.5--50\% of the cell's original depth; TTT-Discover's gain on the primary metric falls monotonically with test depth on all 14 UMI datasets and becomes a loss on 13 of them at 50\%.

\begin{figure}[h]
\centering
\BeginAccSupp{method=escape,Alt={Relative to MAGIC v1.0.0, program-search systems other than SimpleTES gain on the primary metric and lose against the truth in every dataset-depth pair but a few near zero on the metric, whereas expert methods and the truth itself lose on the metric and gain against the truth.}}\includegraphics{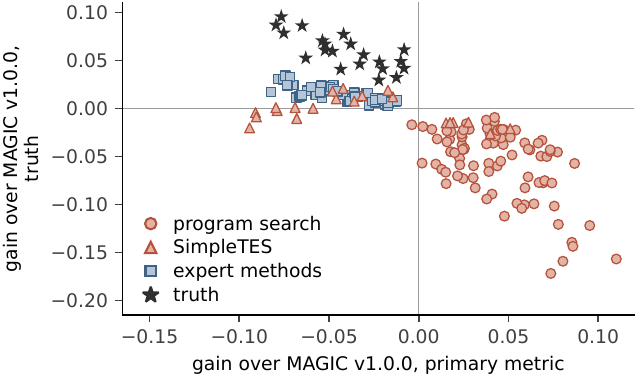}\EndAccSupp{}
\caption{\textbf{Every dataset--depth pair of downsampled ground truth.} Gain over MAGIC v1.0.0 on the primary metric (x) and in error against the truth (y); positive is better on both axes. Expert methods: MAGIC v1.1, DCA and CellMapper.}
\label{fig:pairs}
\end{figure}

\paragraph{Downsampled ground truth.} Eligible cells are those with at least 20{,}000 molecules (training plus test) in the UMI datasets and all cells in the two preregistered read-count datasets; a dataset needs at least 300 eligible cells, of which at most 5{,}000 are kept at random. The seven datasets and cells kept: allen\_brain\_atlas 5{,}000, mouse\_hspc\_nestorowa2016 1{,}920, hcla 930, immune\_cell\_atlas 1{,}453, mouse\_pancreas\_atlas 3{,}580, tabula\_sapiens 1{,}955, tnbc\_wu2021 805. Each entry is thinned binomially to the target depth (1{,}000, 2{,}000 or 5{,}000) and then split as the platform splits (training fraction 0.9), seeds 0--2; genes with no training count are dropped from output and truth. The outputs ranked in \cref{fig:truth} are no denoising, MAGIC v1.0.0, its depth map, MAGIC v1.1, $k$NN smoothing, ALRA, DCA, CellMapper, TTT-Discover (two variants), EvoDuet, SimpleTES, PR \#39, Aster and TusoAI, restricted to those present in every seed of a pair. \Cref{fig:pairs} shows every pair behind the medians of \cref{fig:mechanism}d.

\paragraph{Parametric search.} Variance-stabilizing transform in \{square root, Anscombe, $\log(1+x)$, none\}, neighbors $k\in[3,15]$, diffusion steps $t\in[1,6]$, exponent $\gamma\in[0.5,2.5]$ applied to proportions, mixing weight $\alpha\in[0,1]$ with the raw proportions; (square root, 5, 3, 1, 0) is MAGIC v1.0.0. SciPy differential evolution with integrality on the first three parameters, population size 8 per parameter (Sobol initialization, rounded up to 64), 9 iterations after initialization (640 evaluations), no polishing, seed equal to the run seed (0--4). The reward is computed on the pancreas split that TTT-Discover's reward uses, under its validity constraint; invalid programs receive a penalty.

\paragraph{LLM-guided search.} Qwen3-8B (non-thinking mode, bf16, vLLM), temperature 0.7, top-$p$ 0.8, at most 6{,}144 new tokens, on two RTX 5090 GPUs. Candidates are generated in batches of 32; each parent is drawn with probability 0.7 from the 8 best valid programs and otherwise uniformly from all valid programs, and every program is kept. Each evaluation has a 400-second limit. Qwen3-32B uses its official FP8 weights on one A100 GPU shared with other jobs (vLLM 0.34.0, at most 58\% of GPU memory); the A100 has no FP8 arithmetic, so vLLM runs the FP8 weights with a weight-only kernel. The R0 and R2 runs of a seed share one engine, with each run's parent draws, prompts and sampling seeds as when run alone. Re-scoring 40 Qwen3-8B programs on the A100 reproduced every validity decision and all three criteria to a relative $10^{-10}$. The prompt is TTT-Discover's system prompt with its evaluation code; for R2 the description and code of the mean squared error are replaced by those of U2. Seeds 0--3 for each model and reward, 1{,}500 candidates per run.

\paragraph{Truth from molecules not used in the input.} The truth shares 3--20\% of its molecules with the input (under 0.5\% for read counts). To remove this overlap, it is rebuilt from each deep cell's remaining molecules (the deep counts minus the thinned input, at least 19{,}000 molecules per cell), with everything else unchanged. TTT-Discover, EvoDuet, Aster and TusoAI are again significantly further from the truth than MAGIC v1.0.0 in all 21 pairs; the median Kendall $\tau$ with error against the truth is $-0.09$ for the primary metric, 0.79 for U1 and 0.58 for U2; the truth has the lowest error in all 63 pair--seed combinations.

\paragraph{Depth of the truth.} A truth computed from finitely many molecules is itself shrunk in expectation (\cref{prop:compress}a), most for lowly expressed genes, so it should favor shrunk outputs. We test this on the five UMI datasets at depth 2{,}000 (3 seeds) by thinning the molecules not used in the input to 25\%, 50\% and 100\%, a median of about 7{,}000, 15{,}000 and 30{,}000 molecules per cell. We predicted that each system's excess error over MAGIC v1.0.0 grows with the depth of the truth for TTT-Discover, EvoDuet, Aster and TusoAI. It does in 19 of 20 system--dataset combinations (seed means; the exception is Aster on hcla, where it rises and then falls slightly). For SimpleTES, which is not worse than MAGIC v1.0.0 on most of these datasets, the excess falls on 4 of 5; for MAGIC v1.1 and DCA it falls on all five, so their advantage grows too.

\begin{table}[h]
\caption{\textbf{Negative control on SLDBench.} Per task and generator: mean official $R^2$ of the truth $\mu$, the initial program and the two program-search results over 500 draws, and Kendall $\tau$ between official score and error against $\mu$ over the four non-truth programs (initial program, the two search results and a per-group constant; $\tau$ is a multiple of $\tfrac13$).}
\label{tab:control}
\centering
\footnotesize
\setlength{\tabcolsep}{2.5pt}
\begin{tabular}{@{}lccccc@{}}
\toprule
Generator & $\mu$ & Initial & SimpleTES & EvoDuet & $\tau$ \\
\midrule
\multicolumn{6}{@{}l}{\emph{parallel}} \\
initial & 0.9998 & 0.9997 & 0.9992 & 0.9992 & 1 \\
SimpleTES & 1.0000 & 0.9992 & 1.0000 & 1.0000 & 1 \\
EvoDuet & 1.0000 & 0.9994 & 1.0000 & 1.0000 & 1 \\
\multicolumn{6}{@{}l}{\emph{domain mixture}} \\
initial & 0.875 & 0.828 & $0.773^a$ & 0.815 & 1 \\
SimpleTES & 0.999 & 0.786 & $0.998^a$ & 0.997 & 1 \\
EvoDuet & 0.999 & 0.791 & $0.997^a$ & 0.998 & 1 \\
\bottomrule
\end{tabular}

\vspace{2pt}
\raggedright\footnotesize
$^a$ Median over successful fits: SimpleTES's least-squares fit failed in 11, 2 and 1 of the 500 draws in these pairs, and one diverged fit makes the mean uninformative.
\end{table}

\paragraph{Independent SLDBench generator.} Per group and output, ridge least squares on a full quadratic in the inputs (an input is log-transformed when positive and spanning more than a factor of 10), fitted to all measured points; otherwise as in \cref{sec:control} (500 draws, official evaluator). Truth $R^2$: 0.9995 on \emph{parallel}, 0.972 on \emph{domain mixture}, the highest in both; Kendall $\tau=1$ between official score and error against $\mu$ over the four programs in both; relative to the initial program, EvoDuet gains $+0.208$ on the official score and $+0.220$ on the truth on domain mixture, and SimpleTES's difference is not significant on either.

\paragraph{Downstream task.} \Cref{tab:downstream} gives the accuracy of a cell-type classifier on each output. All five program-search systems are below MAGIC v1.0.0 on both datasets (EvoDuet on pancreas by less than 0.1 points). So are MAGIC v1.1 and DCA, which are closer to the truth, and on lung no denoiser is more accurate than the undenoised data. The classifier therefore does not separate outputs as the truth does, and we draw no conclusion from it. Cell types are predicted by a $k$NN classifier ($k=15$) on the first 50 principal components of each output's $\log(1+\mathrm{CP10k})$, scored by stratified 5-fold cross-validation (accuracy and macro-F1), on pancreas and lung with seeds 0--2; cell types with fewer than 10 cells are dropped.

\begin{table}[h]
\caption{\textbf{Cell-type accuracy after denoising.} Mean over seeds 0--2, in percent. $^\dagger$Program-search systems. Descriptive.}
\label{tab:downstream}
\centering
\small
\begin{tabular}{@{}lcc@{\hspace{2.5em}}lcc@{}}
\toprule
Output & Pancreas & Lung & Output & Pancreas & Lung \\
\midrule
No denoising & 97.2 & 94.8 & PR \#39 & 98.2 & 94.4 \\
MAGIC v1.0.0 & 97.8 & 94.2 & TTT-Discover$^\dagger$ & 96.1 & 91.2 \\
MAGIC v1.1 & 96.6 & 89.0 & EvoDuet$^\dagger$ & 97.7 & 93.6 \\
DCA & 97.2 & 93.0 & SimpleTES$^\dagger$ & 97.3 & 93.0 \\
CellMapper & 98.0 & 94.3 & Aster$^\dagger$ & 97.3 & 93.5 \\
ALRA & 96.4 & 90.8 & TusoAI$^\dagger$ & 88.7 & 75.7 \\
$k$NN smoothing & 96.3 & 87.4 & MAGIC v1.0.0, depth map & 97.8 & 93.5 \\
\bottomrule
\end{tabular}
\end{table}

\paragraph{Batch integration and cell--cell communication.} Semi-synthetic batch data: from each of three Census datasets (dkd, gtex\_v9, immune\_cell\_atlas) the largest real batch is the batch-free truth (cell types with at least 30 cells, at most 12{,}000 cells), split into three pseudo-batches and thinned per gene and batch with probability $\min(1,e_b s_{bg})$, $s_{bg}=\exp(\mathcal N(0,\sigma^2))$, $e_b\sim U(0.5,0.9)$; $\sigma\in\{0.3,0.6\}$, cell-type proportions balanced or imbalanced (Dirichlet(1) proportions, with one cell type in a single batch), 3 seeds. Cell--cell communication: the Open Problems v1 ligand--target task on the triple-negative breast cancer data it uses, with the platform's metric ported from the v1 repository and LIANA 0.1.9; the reference has 812 candidate pairs, 166 of them positive.

\section{Two other tasks: further results}
\label{app:beyond}

\paragraph{Batch integration.} Methods output corrected features, an embedding or a nearest-neighbor graph; batches stand for, for example, different laboratories. \emph{Distance from the truth}, defined on semi-synthetic data only: for an embedding, the fraction of a cell's 14 nearest neighbors in the output embedding that are among its 14 nearest neighbors in the PCA of the batch-free truth; for a graph, the same fraction for the 14 neighbors closest by the graph's own distances (degree-matched). In all 9 configurations where The Station's program beats ComBat on the platform score, its overlap is lower on both: 0.14--0.27 for the graph and 0.16--0.27 for the embedding, against 0.29--0.49 for ComBat on both. (Its graph has about 78 neighbors per cell against about 22 for ComBat, so recall-type overlaps favor it slightly in the imbalanced configurations.) The 13 metrics are those of the platform's batch integration task v2.0.0; the truth output is the batch-free normalized counts as features and their PCA as embedding. For ERA \cite{aygun2025era}, whose program is not public, we reimplemented the described structure; its graph is further from the truth than ComBat's in all 12 configurations, but it beats ComBat on the platform score in only 6, so the preregistered prediction that it beats ComBat on the score while moving away from the truth fails for it. Shrinkage toward cluster centers lowers this score, so the gap is over-correction, not the denoising mechanism. Two label-free changes to the truth's own graph, unit edge weights and a batch-balanced graph, raise its score: in each of the 6 imbalanced configurations one of them scores above the truth, by 0.008--0.019 (seed means).

\paragraph{Second batch-effect model.} One scaling factor per batch, cell type and gene, $s_{bgt}=\exp(\mathcal N(0,\sigma^2))$, otherwise as in \cref{app:details}; within a batch the effect correlates across cell types at $-0.001$ (0.99 in the first model). Only the controls, ComBat and The Station's program were run. Over-corrected outputs score above the truth in all 6 imbalanced configurations (The Station's in 5, the truth embedding with The Station's batch-balanced graph in 4); The Station's program beats ComBat in 12 of 12 configurations (one within seed noise) and its graph and embedding are further from the truth in all 12 (degree-matched graph overlap 0.15--0.28 against 0.27--0.48 for ComBat).

\paragraph{Cell--cell communication.} Random rankings score near the base rate. The system reports 0.248 for its program, the 99th percentile of random rankings; our rerun gives 0.218 with its default settings and at most 0.247 over 72 settings. Second dataset: the platform's v1 source--target task on a mouse brain atlas (506 candidate pairs, 26 positive), scored by the same code; it has no published results, so there is no reproduction gate. The constant attains 0.526, exactly $(1+\text{base rate})/2$; the LIANA methods 0.04--0.12; random rankings 0.057 on average (99th percentile 0.115).

\section{Search trajectories}
\label{app:trajectory}

Addendum three predicted that along each search path, as the reward improves, the criteria not used as reward should get worse under R0 and better under R1 and R2. We test this by Kendall $\tau$ between candidate index and each criterion over the successive improvements of the reward, on the search set (\cref{tab:traj}).

\begin{table}[h]
\caption{\textbf{Trajectory predictions on the search set.} Seeds in which the predicted sign of Kendall $\tau$ holds.}
\label{tab:traj}
\centering
\small
\begin{tabular}{@{}lllll@{}}
\toprule
Run & Criteria tested & Predicted & Seeds holding & $\tau$ range \\
\midrule
Parametric, R0 & U1, U2 & $\tau>0$ & 5/5, 5/5 & 0.24 to 0.47; 0.07 to 0.36 \\
Parametric, R1 & U2 & $\tau<0$ & 5/5 & $-0.89$ to $-0.44$ \\
Parametric, R2 & U1 & $\tau<0$ & 5/5 & $-0.87$ to $-0.52$ \\
Qwen3-8B, R0 & U1, U2 & $\tau>0$ & 0/4, 0/4 & $-0.81$ to $-0.28$; $-0.82$ to $-0.37$ \\
Qwen3-8B, R2 & U1 & $\tau<0$ & 4/4 & $-0.88$ to $-0.56$ \\
Seed-Coder-8B, R0 & U1, U2 & $\tau>0$ & 0/4, 0/4 & $-0.45$ to $-0.20$; $-0.70$ to $-0.14$ \\
Seed-Coder-8B, R2 & U1 & $\tau<0$ & 4/4 & $-0.92$ to $-0.64$ \\
Qwen3-32B, R0 & U1, U2 & $\tau>0$ & 1/4, 1/4 & $-0.50$ to 0.13; $-0.60$ to 0.09 \\
Qwen3-32B, R2 & U1 & $\tau<0$ & 4/4 & $-0.79$ to $-0.21$ \\
\bottomrule
\end{tabular}
\end{table}

The prediction for R0 was joint over both kinds of search and is therefore not met: in the LLM-guided search the criteria improve together with the reward along the path. The prediction for R1 and R2 holds in all runs. At the end points, outside the search set, two LLM-guided R0 programs' primary-metric gains do not carry over: they beat MAGIC v1.0.0 in 11 (Qwen3-8B, seed 1) and 10 (Seed-Coder-8B, seed 2) of 23 settings. In the first of these seeds the R2 program beats the R0 program on the primary metric as well as on the truth, so prediction (b) holds in 3 of 4 Qwen3-8B seeds; every other prediction holds in 4 of 4 seeds for both 8B models. Two Qwen3-8B R2 programs (seeds 2 and 3) are further from the truth than MAGIC v1.0.0, in 7 and 5 of 7 datasets, although they are better on U1 and U2 in most settings: a proper criterion fixes where the optimum lies, not the order of every two programs away from it, and an average of proper scores weights entries by their uncertainty \cite{bolin2019scale}. Two Qwen3-8B R2 programs (seeds 1 and 3) also correlate with the depth map ($r=0.70$ and 0.68).

Post hoc, the trajectories show what the searches found first. In all eight 8B-model R0 runs, the first improvement over MAGIC v1.0.0 was the all-zero output: exactly in four runs, and in the other four with one nonzero gene in each of 69 of the 1{,}937 cells. Three of the four Qwen3-32B R0 runs also started there, with at most 1{,}936 nonzero entries; the fourth started from an output with no zero entries, and it is the one LLM-guided R0 run in which U1 and U2 worsened along the path, as predicted. The 8B-model ones score 0.2174--0.2175 on the primary metric against 0.2314 for MAGIC v1.0.0 (the three Qwen3-32B ones 0.2144--0.2174), and the same on U2, where MAGIC v1.0.0 scores 0.1687; for such outputs the two criteria coincide. The searches then moved away from them, and the criteria improved together with the reward from there on, which is why $\tau$ is negative; in every such run the sign is unchanged when these points are removed. At the end of every run, U1 and U2 on the search set were still worse than for MAGIC v1.0.0 (U2: 0.175--0.209 against 0.169). The all-zero output had also appeared in a smoke test before addendum three was written, so its appearance was not a prediction.

\section{Survey of evaluators used by program search}
\label{app:survey}

\Cref{tab:survey} classifies the evaluators on which program-search systems report gains. Class 1: the held-out data are the target itself (or an unbiased noisy observation of it) and the score is a proper scoring rule. Class 2: the score is defined by a simulator, a learned model of reality or a judge, so the risk is the gap between that and reality, which is outside this paper. Class 3: there is no measured truth, the platform constructs a stand-in target, and the score is improper or not shown to be proper with respect to the scientific target. Our census (compiled in December 2026 from the papers of AI-scientist and program-evolution systems) lists 27 claims of a system on a single-cell task: 16 fall in class 3 (20 if perturbation-response scores on held-out cells are counted as stand-ins), 3 in class 2 and 8 in class 1.

\begin{table}[h]
\caption{\textbf{Evaluators used by program-search systems, classified by whether the score is optimized at the truth.}}
\label{tab:survey}
\centering
\small
\begin{tabular}{@{}p{4.2cm}p{5.0cm}p{4.0cm}l@{}}
\toprule
Task (score) & Relation of held-out data to the target & Optimum of the score & Class \\
\midrule
Scaling-law discovery, SLDBench (held-out $R^2$) & measured losses = true law + zero-mean noise & conditional mean & 1 \\
Symbolic regression, LLM-SRBench (NMSE) & data from a true equation + zero-mean noise & true equation & 1 \\
Cognitive models, CogFunSearch (held-out likelihood) & held-out choices sampled from the mechanism & true choice probabilities & 1 \\
Neural activity, ZAPBench (MAE) & future activity = true activity + noise & conditional median & 1 \\
Forecasting, GIFT-Eval (MASE, CRPS); COVID-19 hub (WIS) & future values are the target & conditional median; true distribution & 1 \\
Perturbation response (RMSE, MMD) & held-out cells sampled from the true response & true mean; true distribution & 1 \\
Simulator and model-based targets; LLM judges & score defined by a model of reality & optimum of that model & 2 \\
\midrule
Single-cell denoising, Open Problems (log-normalized MSE) & test molecules: binomial thinning of the same cell & shrunk expression (\cref{prop:compress}) & 3, improper \\
Cell--cell communication, Open Problems (AUPRC) & reference inferred from cytokine activity & a constant score beats all methods & 3, improper \\
Batch integration, Open Problems (13 scaled metrics) & no batch-free truth defined & over-corrected outputs beat the truth (\cref{sec:beyond}) & 3, not optimal at truth \\
Variant--gene linking (gold-set enrichment) & incomplete gold set biased to well-studied genes & unknown & 3, unproven \\
\bottomrule
\end{tabular}
\end{table}

\end{document}